\documentclass[11pt]{article}

\usepackage[preprint]{acl}

\usepackage{times}
\usepackage{latexsym}
\usepackage{geometry} %
\usepackage{booktabs} %
\usepackage{caption} %
\usepackage{graphicx} %
\usepackage{xcolor} 
\usepackage{tabularray} 
\usepackage{longtable}
\usepackage{array}
\usepackage{listings}
\usepackage{enumitem}
\usepackage{multirow}

\usepackage[T1]{fontenc}

\usepackage[utf8]{inputenc}

\usepackage{microtype}

\usepackage{inconsolata}

\usepackage{graphicx}
\usepackage{amssymb}

\title{MapSearchBench: Evaluating and Enhancing LLMs for Intelligent Map Search with Real-World User Interactions}

\author{Chuyue Wang$^\dagger$ \\
  Zhongguancun Academy \\
  \texttt{chuyuewang0710@gmail.com} \And
  Zhen Tu \\
  Tencent Inc. \\
  \texttt{cherrytu@tencent.com} \And
  Yuru Li \\
  Tencent Inc. \\
  \texttt{yuruli@tencent.com}
  \AND
  Hongsheng Wu \\
  Tencent Inc. \\
  \texttt{hongshengwu@tencent.com } \And
  Yuxi Wu \\
  Alibaba Group \\
  \texttt{wyx2046@gmail.com } \And
  Jie Feng$^\ddagger$ \\
  Zhongguancun Academy \\
  \texttt{fengj12ee@hotmail.com } \And
  Ruifang Li \\
  Tencent Inc. \\
  \texttt{finali@tencent.com}}

\begin{document}
\maketitle
\footnotetext[1]{Work done during an internship at Tencent.}
\footnotetext[2]{Corresponding author.}
\begin{abstract}
Online map search is moving beyond keyword retrieval toward conversational and agentic interaction, where users express spatial constraints, local-service needs, and multi-step planning intents in natural language. Existing geospatial and local-search benchmarks do not fully capture this pipeline, which involves query routing, intent understanding, evidence-grounded response generation, and end-to-end system behavior. We introduce \textbf{MapSearchBench}, a real-world benchmark built from anonymized user interactions collected from a large-scale commercial map application. It evaluates LLMs across staged map-search tasks, including scene routing, macro and micro intent recognition, controlled response generation, and end-to-end response quality. MapSearchBench combines accuracy-based metrics with five-dimensional response scoring, multi-judge evaluation, and controlled pairwise comparison. Experiments across 17 models and 4 complete systems show that domain adaptation substantially improves map-search understanding, while response generation and end-to-end performance depend on evidence synthesis, grounding, and service-aware system design. These findings suggest that intelligent map search requires diagnostic evaluation across pipeline stages rather than a single aggregate score.MapSearchBench is open-sourced at \url{https://anonymous.4open.science/r/MapSearchBench-0336}.
\end{abstract}

\section{Introduction}

Online map search is becoming an increasingly important interface between users and the physical world. Users no longer interact with map services only through short keyword queries such as place names or addresses. Instead, they ask conversational and often underspecified questions, such as finding nearby services under time constraints, searching for places that satisfy multiple spatial and semantic conditions, or planning multi-step activities across locations. Large language models (LLMs) provide a promising foundation for such intelligent map search because they can interpret natural language, reason over constraints, and generate user-facing responses.

However, intelligent map search is not a standard question-answering task. A map-search system must first decide how a query should be processed, then identify the user's semantic and spatial intent, retrieve or use map-specific evidence, and finally generate a response that is accurate, useful, and compliant with map-service constraints. These stages require different capabilities. For example, routing a query to a lightweight retrieval engine is different from recognizing that a request requires agentic search; identifying whether a user is searching nearby, along a route, indoors, or at city scale is different from determining whether the user wants a place, a product, or geographic knowledge. A benchmark that only evaluates final answers cannot reveal where a model fails in this pipeline.

Existing benchmarks only partially cover this space. Geographic question answering and geospatial reasoning benchmarks study whether models understand geographic facts or spatial relations~\citep{mai2021geoqa,roberts2023gpt4geo,dihan2024mapeval}. Urban and multimodal benchmarks evaluate broader city-level or visual urban understanding~\citep{feng2025citybench,zhou2025urbench}. Recent local-service and agentic-search benchmarks move closer to real user needs~\citep{he2025localsearchbench,lan2025benchmarking}, while general agent benchmarks examine tool use, browsing, or multi-step problem solving in open domains~\citep{mialon2023gaia,yao2024tau,wei2025browsecomp,du2025deepresearch}. These efforts are valuable, but they do not fully evaluate the decision chain of real map search. As a result, it remains unclear whether current LLMs fail because they misunderstand the query, choose the wrong processing path, misuse retrieved evidence, or lack sufficient evidence coverage. Appendix~\ref{app:benchmark_comparison} provides a detailed comparison between MapSearchBench and these benchmarks, showing that MapSearchBench is the only benchmark covering the complete map-search decision chain from routing to end-to-end response evaluation.

To address this gap, we introduce \textbf{MapSearchBench}, a benchmark for evaluating LLMs in realistic intelligent map search. MapSearchBench is constructed from anonymized real-world user interactions collected from a large-scale commercial map application and annotated by domain experts. It organizes evaluation into task-specific subsets with 400 labels for scene routing, 556 labels for macro intent recognition, 629 labels for micro intent recognition, 855 controlled response-generation cases, and 73 end-to-end response cases. The benchmark follows the structure of a practical map-search pipeline. It first evaluates whether a model can route a query to the appropriate processing tier, then tests whether it can infer both coarse-grained intent and fine-grained where/what attributes, and finally assesses response quality under controlled and end-to-end settings.

MapSearchBench further provides a multi-layered evaluation protocol. For query understanding, we use accuracy-based metrics at different granularities. For controlled response generation, we evaluate models using a five-dimensional rubric covering spatial-temporal integration, user demand satisfaction, platform compliance, retrieval/result processing, and output presentation. We use multiple independent LLM judges and blind pairwise comparison to reduce reliance on a single scoring scale. For end-to-end evaluation, we assess complete systems using absolute multi-dimensional scores, allowing us to examine how search, grounding, and generation interact in realistic usage.

The experimental results highlight why a staged benchmark is necessary. Domain-specific supervision yields large gains on query understanding, especially for routing decisions and fine-grained where/what intent prediction. At the same time, response generation under shared retrieved evidence depends more on a model's ability to filter, synthesize, and present map evidence, where strong general-purpose LLMs remain highly competitive. In the end-to-end setting, our production-style map-search pipeline achieves the second-best absolute score among four complete systems. Taken together, these findings show that intelligent map search cannot be assessed by a single aggregate score. Routing, intent understanding, evidence-grounded response generation, and system-level search behavior need to be evaluated separately.

Our contributions are summarized as follows:
\begin{itemize}
    \item We introduce \textbf{MapSearchBench}, a real-world benchmark for intelligent map search that covers query routing, macro and micro intent recognition, controlled response generation, and end-to-end response evaluation.
    \item We design a diagnostic evaluation protocol that combines task-specific accuracy metrics, five-dimensional response scoring, multi-judge evaluation, and end-to-end system assessment.
    \item We provide a broad empirical study across query-understanding models, response generators, and complete map-search systems, including a domain-adapted Hunyuan-7B model that demonstrates the effectiveness of MapSearchBench-style supervision for lightweight map-search understanding.
\end{itemize}

\section{Methods}

\begin{figure*}[htbp]
\centering

\makebox[\textwidth][c]{
    \includegraphics[width=1.0\textwidth]{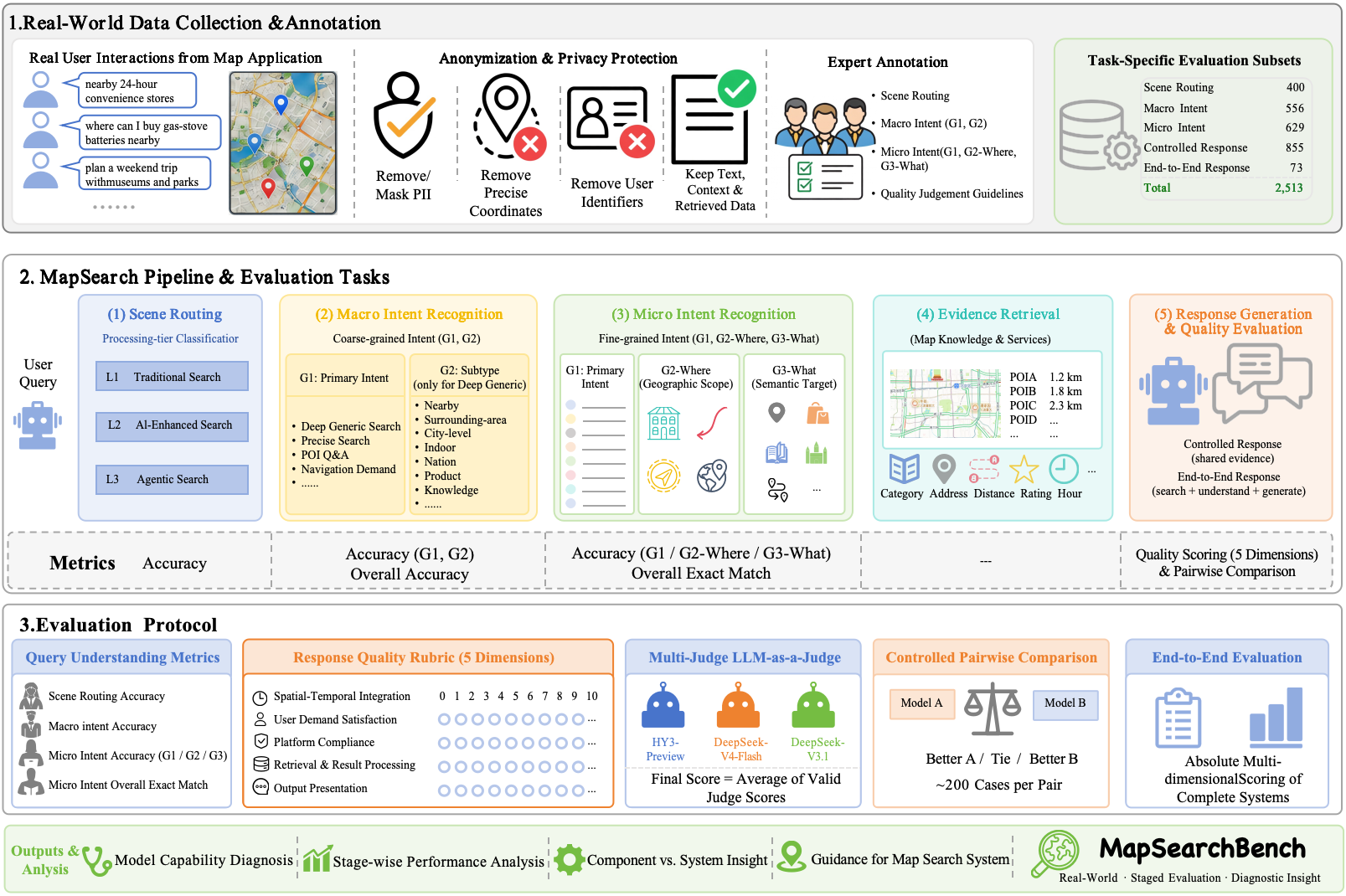}
}
\caption{
Overview of MapSearchBench. The benchmark evaluates intelligent map search from query understanding to response quality assessment. Query understanding is measured with routing and intent accuracy, while response quality is assessed through a five-dimensional rubric, multi-judge LLM scoring, controlled pairwise comparison, and end-to-end system evaluation.
}
\label{fig:benchmark_overview}
\vspace{-10pt}
\label{fig:Benchmark Overview}
\end{figure*}

\label{sec:method}
\subsection{Overview}

MapSearchBench is designed to evaluate LLMs in realistic intelligent map search, where a model must not only understand geographic expressions but also decide how a query should be processed and how the final response should be presented. Unlike conventional geospatial QA benchmarks that mainly test factual knowledge or isolated spatial reasoning, map search is a pipeline task. A user query may require lightweight keyword retrieval, semantic intent parsing, or multi-step agentic search. To capture this structure, MapSearchBench separates evaluation into two complementary parts, query understanding and response quality assessment. The query understanding part evaluates whether a model can route a query to the appropriate processing tier and convert it into executable semantic and spatial intent labels. The response quality part evaluates whether a model or system can generate useful, grounded, and well-structured map-search answers.

Figure~\ref{fig:benchmark_overview} summarizes the evaluation framework: accuracy-based metrics for query understanding, combined with five-dimensional rubric scoring, multi-judge LLM-as-a-Judge evaluation, and controlled pairwise comparison for response quality, plus an end-to-end setting where complete systems must perform search, interpretation, and response generation jointly (§2.3--2.4). Thus, MapSearchBench can reveal not only which model performs better, but also why a model fails, whether due to incorrect routing, intent confusion, weak evidence grounding, or poor response structure.

\vspace{-5pt}
\subsection{Data Construction}

We construct MapSearchBench from real-world user interactions collected from Tencent Map. The raw logs contain diverse map-search requests ranging from simple POI lookups to complex multi-constraint planning queries. To protect user privacy, we apply a strict anonymization pipeline. Personally identifiable information, precise coordinates, phone , and user identifiers are removed or masked, and only the textual query, coarse-grained contextual information required for task labeling, and retrieved map evidence used for response evaluation are retained. This design preserves the linguistic and spatial complexity of real user requests while satisfying privacy and compliance requirements.

\vspace{-3pt}
Because real map-search traffic is highly imbalanced, directly sampling from logs would over-represent frequent simple queries such as nearby POI lookup and under-represent long-tail cases involving ambiguous intent, multiple constraints, or cross-region reasoning. We therefore adopt a complexity-aware sampling strategy: queries are first grouped by preliminary scene types and intent patterns, then sampled to ensure coverage of different difficulty levels, from traditional keyword retrieval to AI-enhanced semantic search and agentic multi-step search. Table~\ref{tab:benchmark_stats} summarizes the resulting task-specific evaluation subsets.

\begin{table}[!htbp]
\centering
\small
\setlength{\tabcolsep}{4pt}
\begin{tabular}{lcr}
\toprule
\textbf{Subset} & \textbf{Target} & \textbf{Size} \\
\midrule
Scene Routing & Processing-tier classification & 400 \\
Macro Intent & Coarse intent classification & 556 \\
Micro Intent & Fine-grained intent labeling & 629 \\
Controlled Response & Shared-evidence generation & 855 \\
End-to-End Response & Search-understand-generate & 73 \\
\bottomrule
\end{tabular}
\caption{
Statistics of benchmark subsets.
}
\label{tab:benchmark_stats}
\vspace{-15pt}
\end{table}

The annotation process is conducted by a professional third-party annotation service under the direction of our domain experts with experience in map-search product logic and geospatial query understanding. Annotators are trained with detailed guidelines covering label definitions, decision rules, boundary cases, and worked examples for each task. Each query is labeled under the task taxonomy used by MapSearchBench, including its scene-routing label, macro intent, and micro-level spatial-semantic attributes. Each query is independently labeled by two annotators, and cases with disagreement are escalated to a senior reviewer for adjudication. Annotators are also required to provide short rationales that justify their labels, especially for ambiguous or multi-intent queries. Only labels that pass the final consistency check are included in the benchmark. This expert-guided process ensures that the dataset reflects not only surface-level query categories but also the underlying spatial and semantic reasoning required by real map-search systems. Appendix~\ref{app:examples} provides representative task examples, and Appendix~\ref{app:release} describes the release format.

\subsection{Task Formulation}

\begin{table*}[t]
\centering
\small
\setlength{\tabcolsep}{4pt}
\begin{tabular}{p{2.2cm}p{2.8cm}p{4.2cm}p{5.8cm}}
\toprule
\textbf{Task} & \textbf{Label / Dimension} & \textbf{Label Space} & \textbf{Example} \\
\midrule
\multirow{2}{2.2cm}{Scene Routing}
& \multirow{2}{2.2cm}{Processing tier}
& Traditional Search; AI-Enhanced Search; Agentic Search
& ``Starbucks nearby'' $\rightarrow$ Traditional; 
``plan a weekend trip'' $\rightarrow$ Agentic \\
\midrule
\multirow{6}{2.2cm}{Macro Intent}
& $G_1$: Primary intent 
& Deep Generic Search; Precise Search; POI Q\&A; Navigation Demand 
& ``Where is Baicheng Beach?'' $\rightarrow$ Precise Search \\
& $G_2$: Conditional subtype for Deep Generic Search 
& Nearby; Surrounding-area; City-level; Indoor; National; Product; Knowledge 
& ``nearby 24-hour convenience stores'' $\rightarrow$ Nearby; 
``where to buy gas-stove batteries'' $\rightarrow$ Product \\
\midrule
\multirow{9}{2.2cm}{Micro Intent}
& $G_1$: Primary intent 
& Deep Generic Search; Precise Search; POI Q\&A; Navigation Demand; Map Demand; Dialogue; Travel Guide 
& ``show real-time buses nearby'' $\rightarrow$ Map Demand \\
& $G_2$: Where 
& Basic local; Surrounding-area; City-level; Indoor; Along-route; National 
& ``charging stations along the Shanghai-Chongqing Expressway'' $\rightarrow$ Along-route \\
& $G_3$: What 
& Place; Product; Knowledge; Route 
& ``where can I buy watch straps nearby'' $\rightarrow$ Product \\
\bottomrule
\end{tabular}
\caption{
Task taxonomy in MapSearchBench. Macro Intent provides an operational coarse-grained taxonomy, while Micro Intent disentangles the geographic scope ($G_2$-Where) from the semantic target ($G_3$-What).
}
\vspace{-15pt}
\label{tab:task_taxonomy}
\end{table*}

Table~\ref{tab:task_taxonomy} summarizes the label spaces and representative examples for the query-understanding tasks. We organize MapSearchBench into four evaluation tasks that correspond to the major decision points in an intelligent map-search pipeline. The first three tasks evaluate query understanding, including processing-tier selection and intent parsing, while the fourth task evaluates response generation quality. This formulation allows us to separately examine whether a model fails because it routes a query incorrectly, misunderstands the user's spatial intent, or generates an inadequate final response.

\paragraph{Scene Routing.}
Scene Routing evaluates whether a model can determine the appropriate processing tier for a user query before expensive retrieval or generation is invoked. This task is necessary because real map-search queries vary substantially in complexity. Some can be answered by direct keyword retrieval, while others require semantic expansion or multi-step agentic reasoning. We formulate Scene Routing as a three-way classification task. Given a query $q$, the model predicts one of three labels. $L_1$ for traditional keyword-based retrieval, $L_2$ for AI-enhanced semantic search, and $L_3$ for agentic search that requires multi-step reasoning or tool use. The annotation criterion is grounded in the semantic requirements of the query itself rather than in how any particular system implements it: $L_2$ covers queries answerable by a single semantic retrieval step, while $L_3$ requires multiple dependent retrieval or reasoning steps regardless of the underlying engine. For example, multi-constraint queries that require multi-step POI filtering are labeled $L_3$. This task measures whether a model can make cost-aware routing decisions, which is crucial for balancing latency and intelligence in practical map-search systems. For example, ``Starbucks nearby'' is typically routed to $L_1$, while ``find a quiet place nearby with few people and preferably a mountain-top view'' requires a higher-level semantic or agentic search path.

\paragraph{Macro Intent Recognition.}
Macro Intent Recognition evaluates whether a model can identify the high-level map-search intent of a query. We define $G_1$ as the primary intent, including Deep Generic Search, Precise Search, POI Question Answering, and Navigation Demand. Since Deep Generic Search covers a broad range of exploratory map-search behaviors, we further annotate a conditional $G_2$ label for this category, such as nearby search, surrounding-area search, city-level search, indoor search, national search, product search, and knowledge-oriented search. This macro taxonomy provides an operational view of how a query should be handled by downstream map-search modules.

\paragraph{Micro Intent Recognition.}
Although Macro Intent Recognition provides executable intent categories, its $G_2$ labels mix two different factors. The spatial scope of the search and the semantic target of the request. For example, a query such as ``where buy gas-stove batteries nearby'' is both a nearby search and a product search. To avoid forcing such queries into a single mixed label, we introduce Micro Intent Recognition, which decomposes Deep Generic Search into two orthogonal dimensions. $G_2$-Where describes the geographic scope, such as basic local, surrounding-area, indoor, city-level, along-route, or national search. $G_3$-What describes the semantic target, such as place, product, knowledge, or route search. Given a query $q$, the model predicts $(g_1, g_2, g_3)$, separating where the user wants to search from what wants to find.

\paragraph{Response Quality Evaluation.}
While the previous tasks evaluate query understanding, map search ultimately requires a model to produce useful responses for users. We therefore include Response Quality Evaluation to assess the final output quality. We consider two complementary settings. In the controlled response setting, all models are given the same user query and retrieved map evidence, and are asked to generate an answer. This setting isolates response generation ability under shared evidence. In the end-to-end setting, models receive only the user query and must complete the search-understanding-generation process by themselves. This setting evaluates the full system-level capability using absolute multi-dimensional scoring.

\vspace{-8pt}
\subsection{Evaluation Protocol}

MapSearchBench uses task-specific evaluation protocols rather than a single aggregate metric. Query understanding tasks are evaluated with objective accuracy-based metrics, while response generation tasks are evaluated with multi-dimensional quality scoring and pairwise comparison. This design reflects the heterogeneous nature of map search,in that routing and intent parsing require exact label prediction, whereas response generation requires assessing usefulness, grounding, compliance, and presentation quality.

\paragraph{Accuracy-based metrics for query understanding.}
For Scene Routing and Intent Recognition, we report accuracy as the primary metric. For Scene Routing, a prediction is correct if the model assigns the query to the same processing tier as the expert label. For Macro Intent Recognition, we compute overall accuracy over coarse-grained intent categories. For Micro Intent Recognition, we report accuracy at multiple granularities, including the primary intent dimension $G_1$, the geographic-scope dimension $G_2$, the semantic-attribute dimension $G_3$, and the overall exact-match accuracy across the full tuple. These metrics allow us to distinguish whether a model fails at high-level intent recognition or at more fine-grained spatial-semantic decomposition.
\vspace{-10pt}
\paragraph{Multi-dimensional response scoring.}
For response generation, exact-match metrics are unsuitable because multiple valid responses may satisfy the same user request. We therefore score each response with a five-dimensional rubric: spatial-temporal integration, user demand satisfaction, platform compliance, retrieval/result processing, and output presentation. Each dimension is rated on a 10-point scale, and the absolute score is the average of valid dimension scores. Controlled response generation is scored by three LLM judges, and end-to-end response quality by two judges under the same rubric. Table~\ref{tab:response_rubric} summarizes the rubric, and Appendix~\ref{app:prompts} provides simplified prompt templates.

\paragraph{Shared retrieved evidence.}
In the controlled response setting, all models receive the same user query and the same retrieved map evidence. Each evidence set is produced by a fixed map-retrieval pipeline and contains structured POI fields such as name, category, address, distance when available, rating, business hours, tags, and short descriptive snippets. Models are not allowed to access additional search results during generation. This design isolates response generation from retrieval variance and tests how models filter, organize, and present the same evidence. We retain cases with sparse or partially irrelevant retrieval results, since such imperfections are common in real map search. Appendix~\ref{app:shared_evidence} illustrates the shared-evidence format.

\paragraph{Multi-judge evaluation.}
To reduce the bias of a single evaluator, we adopt a multi-judge LLM-as-a-Judge protocol. In the controlled response setting, responses are scored by three independent judges including Hunyuan-3-Preview, DeepSeek-V4-Flash, and DeepSeek-V3.1. We report both individual-judge scores and cross-judge averages, which enables us to examine whether model rankings are stable across evaluators and prevents conclusions from relying on a single judge's preference. Appendices~\ref{app:judge_agreement} and~\ref{app:judge_overlap} report judge-agreement statistics and discuss judge overlap.
\vspace{-5pt}
\paragraph{Pairwise comparison.}
In addition to absolute scoring, we conduct blind pairwise comparison in the controlled response setting to obtain relative preferences between model outputs. For each query, two model responses are randomly ordered and presented as anonymous answers to an LLM judge, which selects the better response or tie. Pairwise comparison complements absolute scoring by reducing sensitivity to judge-specific score calibration and revealing head-to-head capability differences that may be obscured by aggregate scores.

\begin{table}[t]
\centering
\small
\begin{tabular}{p{0.28\linewidth}p{0.62\linewidth}}
\toprule
\textbf{Dimension} & \textbf{Description} \\
\midrule
Spatial-Temporal Integration 
& Whether the response correctly handles location, distance, direction, time, and other spatial-temporal constraints. \\
User Demand Satisfaction 
& Whether the response addresses the user's explicit and implicit needs with relevant and useful recommendations. \\
Platform Compliance 
& Whether the response follows map-service constraints, avoids unsafe or unsupported claims, and respects service boundaries. \\
Retrieval \& Result Processing 
& Whether the response accurately uses retrieved evidence, filters irrelevant results, and synthesizes results logically. \\
Output Presentation 
& Whether the response is clear, concise, well-structured, and easy for users to follow. \\
\bottomrule
\end{tabular}
\caption{
Five-dimensional rubric for response quality.
}
\vspace{-20pt}
\label{tab:response_rubric}
\end{table}

\vspace{-5pt}
\section{Experiments}
\vspace{-5pt}

\begin{table*}[t]
\centering
\small
\setlength{\tabcolsep}{3.6pt}
\renewcommand{\arraystretch}{1.08}
\caption{
Performance comparison across query understanding and controlled response quality. \textbf{ALL} denotes overall accuracy. ST, UD, PC, RP, and OP denote spatial-temporal integration, user demand satisfaction, platform compliance, retrieval/result processing, and output presentation, respectively. For \textsc{Ours}, query-understanding columns report the domain-adapted understanding model, while controlled-response columns report our response generation component. The \textbf{best} results are highlighted in bold, and the \underline{second-best} results are underlined.
}
\vspace{-6pt}
\label{tab:main-performance}
\begin{tabular}{@{} p{2.6cm} c ccc cccc cccccc @{}}
\toprule
& \textbf{Scene}
& \multicolumn{3}{c}{\textbf{Macro Intent}}
& \multicolumn{4}{c}{\textbf{Micro Intent}}
& \multicolumn{6}{c}{\textbf{Controlled Response}} \\
\cmidrule(lr){2-2} 
\cmidrule(lr){3-5} 
\cmidrule(lr){6-9} 
\cmidrule(lr){10-15}
\textbf{Model}
& \textbf{Acc.}
& \textbf{ALL} & \textbf{G1} & \textbf{G2}
& \textbf{ALL} & \textbf{G1} & \textbf{G2} & \textbf{G3}
& \textbf{Avg.} & \textbf{ST} & \textbf{UD} & \textbf{PC} & \textbf{RP} & \textbf{OP} \\
\midrule
OURS & \textbf{0.8600} & \textbf{0.8417} & \textbf{0.9874} & \textbf{0.7507} & \textbf{0.8203} & \textbf{0.9173} & 0.8405 & 0.8348 & \textbf{8.69} & \underline{8.56} & \underline{8.65} & \textbf{7.53} & \textbf{9.18} & \textbf{9.54} \\
MiniMax-M2.7 & \underline{0.4375} & 0.5879 & 0.9561 & 0.5336 & 0.4642 & 0.7663 & 0.9288 & 0.8291 & 6.36 & 6.14 & 5.86 & 6.02 & 6.34 & 7.38 \\
HY3-Preview & 0.4325 & \underline{0.7751} & 0.9518 & \underline{0.6644} & 0.4706 & 0.7377 & 0.9088 & 0.8604 & 7.43 & 7.45 & 6.97 & 6.82 & 7.77 & 8.33 \\
Qwen3-32B & 0.4200 & 0.6385 & 0.9712 & 0.6103 & 0.4738 & 0.7758 & 0.9145 & 0.8718 & 7.00 & 6.99 & 6.39 & \underline{7.19} & 6.71 & 7.82 \\
Qwen3-235B-A22B & 0.4125 & 0.5090 & 0.9694 & 0.4986 & 0.4738 & 0.7727 & 0.9316 & 0.8575 & 7.33 & 7.40 & 6.86 & 7.05 & 7.34 & 8.01 \\
GLM-5.1 & 0.4100 & 0.7058 & \underline{0.9774} & 0.6021 & 0.4817 & 0.7742 & \underline{0.9345} & 0.8632 & 6.46 & 6.14 & 6.05 & 5.35 & 6.43 & 7.77 \\
MiMo-V2-Flash & 0.4075 & 0.4856 & 0.8687 & 0.5501 & 0.4308 & 0.6677 & 0.8604 & 0.8661 & 5.19 & 5.56 & 4.58 & 5.43 & 5.02 & 5.23 \\
DS-V3.1 & 0.4050 & 0.7446 & 0.9676 & 0.6304 & 0.4610 & 0.6979 & 0.9150 & \textbf{0.8886} & 8.49 & 8.44 & 8.31 & 7.05 & 8.86 & \underline{9.49} \\
DS-V3.2 & 0.4025 & 0.7050 & 0.9550 & 0.5759 & 0.4690 & 0.7186 & 0.9117 & 0.8803 & \underline{8.68} & \textbf{8.67} & \textbf{8.74} & 6.99 & \underline{9.13} & 9.42 \\
DS-V4-Flash & 0.3925 & 0.7266 & 0.9353 & 0.6476 & 0.4610 & 0.7440 & 0.9060 & 0.8519 & 8.30 & 8.29 & 8.54 & 6.87 & 8.64 & 9.16 \\
Qwen3-8B & 0.3925 & 0.4299 & 0.8993 & 0.5330 & 0.4626 & 0.7647 & 0.9306 & 0.8497 & 6.42 & 6.54 & 5.81 & 6.73 & 6.16 & 6.94 \\
DS-R1-70B & 0.3875 & 0.5755 & 0.9406 & 0.5549 & 0.4499 & 0.7679 & 0.8889 & 0.8376 & 5.54 & 6.18 & 5.32 & 6.38 & 5.36 & 4.73 \\
Kimi-K2.6 & 0.3800 & 0.6653 & 0.9743 & 0.5355 & \underline{0.4913} & \underline{0.7822} & \textbf{0.9459} & \underline{0.8832} & 7.95 & 8.05 & 7.43 & 6.68 & 7.92 & 8.29 \\
DS-R1-8B & 0.3700 & 0.3525 & 0.7734 & 0.3754 & 0.2655 & 0.5787 & 0.5641 & 0.5470 & 4.34 & 5.02 & 3.69 & 5.71 & 3.67 & 3.79 \\
Hunyuan-7B & 0.3675 & 0.3381 & 0.7824 & 0.4441 & 0.4022 & 0.7281 & 0.8262 & 0.7607 & 6.10 & 5.97 & 5.41 & 5.62 & 6.12 & 7.03 \\
GPT-OSS-120B & 0.3625 & 0.6151 & 0.8723 & 0.5530 & 0.4897 & \underline{0.7822} & \textbf{0.9459} & 0.8746 & 6.56 & 5.63 & 6.11 & 4.68 & 6.33 & 8.90 \\
GPT-OSS-20B & 0.2929 & 0.4227 & 0.7914 & 0.3506 & 0.0276 & 0.1721 & 0.3697 & 0.1758 & 2.86 & 3.03 & 2.20 & 2.95 & 2.18 & 3.33 \\
\bottomrule
\end{tabular}
\vspace{-10pt}
\end{table*}

\begin{figure}[htbp]
\centering
\includegraphics[width=\linewidth]{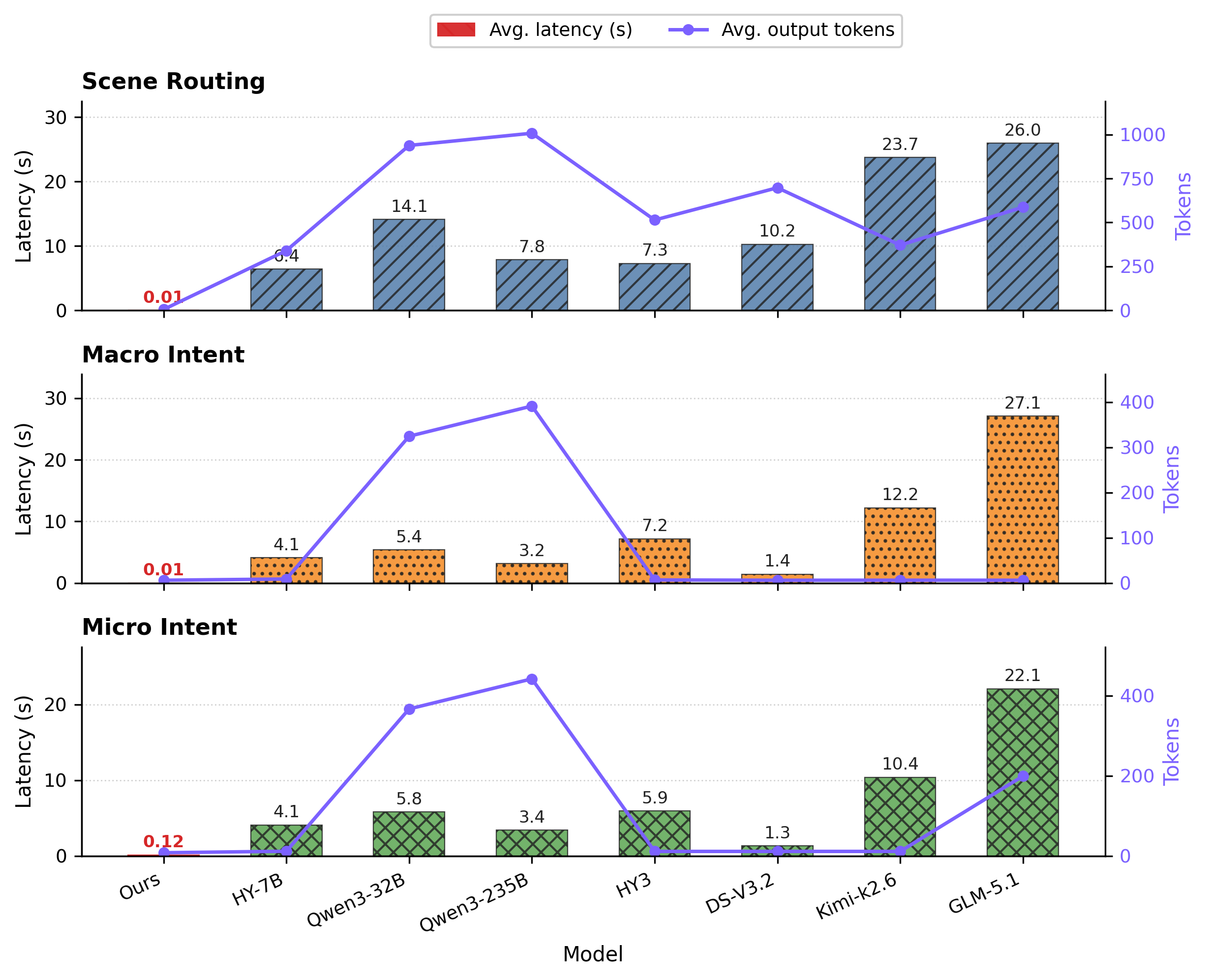}
\caption{
Latency and output-token distribution on the query understanding tasks for representative models.
}
\vspace{-20pt}
\label{fig:latency_token}
\end{figure}

\subsection{Experimental Setup}

\paragraph{Models and systems.}
We evaluate 17 model families or response components for query understanding and controlled response generation, covering Qwen, DeepSeek, GLM, Kimi, MiniMax, GPT-OSS, MiMo, Hunyuan, and \textsc{Ours}. Throughout the experiments, \textsc{Ours} denotes the corresponding component of our map-search system including the domain-adapted query-understanding model for classification tasks, our response generation component for controlled response evaluation, and the complete map-search pipeline for end-to-end evaluation. The query-understanding component is initialized from Hunyuan-7B and trained with full-parameter SFT on 2,899, 3,005, and 3,012 de-duplicated examples for scene routing, macro intent recognition, and micro intent recognition, respectively. Appendix~\ref{app:training} provides additional training details. For end-to-end evaluation, we compare four complete systems, including \textsc{Ours}, DeepSeek-V3.1, DeepSeek-V4-Flash, and Hunyuan-3-Preview.
\vspace{-10pt}
\paragraph{Evaluation.}
We evaluate Scene Routing, Macro Intent Recognition, and Micro Intent Recognition on 400, 556, and 629 labeled instances, respectively. Controlled response generation uses 855 cases with shared retrieved map evidence, while end-to-end response evaluation uses 73 complex queries where each system must search, interpret, and generate jointly. Query-understanding tasks are evaluated with accuracy and exact-match metrics. Response quality is scored with the five-dimensional rubric in Table~\ref{tab:response_rubric}. Controlled response quality uses three independent LLM judges, and end-to-end response quality uses two judges.
\vspace{-5pt}
\subsection{Query Understanding Results}

\paragraph{Overall performance.}
Table~\ref{tab:main-performance} shows that our domain-adapted model substantially outperforms general-purpose LLMs on all query understanding tasks, achieving accuracies of 0.8600, 0.8417, and 0.8203 on Scene Routing, Macro, and Micro Intent Recognition, versus 0.4375, 0.7751, and 0.4913 from the strongest baselines (MiniMax-M2.7, Hunyuan-3-Preview, and Kimi-K2.6, respectively). These results indicate that query understanding in map search remains challenging for general-purpose LLMs, especially for fine-grained spatial-semantic labels.

\paragraph{Fine-grained spatial semantics are the main bottleneck.}
The performance gap is particularly large in Scene Routing and Micro Intent Recognition. Scene Routing requires models to decide whether a query should be handled by traditional retrieval, AI-enhanced semantic search, or agentic search. General-purpose LLMs often lack this system-level notion of map-search processing tiers, leading to unstable routing decisions. Micro Intent Recognition further requires separating what the user wants from where the user wants it, which involves implicit geographic scope, route-based constraints, indoor search, and national-scale reasoning. The large gap on this task suggests that general LLMs can recognize many surface-level intents but struggle to produce executable spatial-semantic signals for map systems.
\vspace{-10pt}
\paragraph{Efficiency.}
Figure~\ref{fig:latency_token} reports the latency and output-token distribution for a representative subset of models on the three query understanding tasks; the full-model version is provided in Appendix~\ref{app:efficiency_full}. All systems are evaluated on H20 GPUs under the same environment. Our domain-adapted understanding model is designed for real-time map-search routing and intent parsing, where the output is constrained to short labels or label tuples rather than open-ended text. As a result, it achieves 0.01 seconds per query for both Scene Routing and Macro Intent Recognition, and 0.12 seconds for Micro Intent Recognition. In contrast, representative general-purpose models often require several seconds to tens of seconds, especially on Scene Routing and Micro Intent Recognition. Finally, few-shot prompting improves Macro $G_1$ accuracy by 8--12 points over zero-shot but leaves $G_2$ well below our SFT model, showing that in-context learning cannot substitute for domain adaptation on fine-grained intent (Appendix~\ref{app:fewshot}).
\vspace{-10pt}
\subsection{Controlled Response Quality}
\vspace{-5pt}
\paragraph{Overall ranking.}
We next evaluate response generation in the controlled setting, where all models are given the same query and retrieved map evidence. As shown in the Controlled Response Quality columns of Table~\ref{tab:main-performance}, \textsc{Ours} obtains the highest cross-judge score of 8.69, followed closely by DeepSeek-V3.2 (8.68), DeepSeek-V3.1 (8.49), and DeepSeek-V4-Flash (8.30), showing that our response component remains competitive under shared evidence. The small gap between \textsc{Ours} and strong general-purpose LLMs suggests that response generation depends on both domain adaptation and general evidence synthesis and presentation ability.
\vspace{-10pt}
\paragraph{Dimension-level analysis.}
The dimension-level scores further explain where high-scoring models gain their advantage. \textsc{Ours} achieves the best scores on retrieval/result processing (9.18), output presentation (9.54), and platform compliance (7.53), indicating that its response component is well aligned with map-specific evidence use and service constraints. DeepSeek-V3.2 obtains the best scores on spatial-temporal integration (8.67) and user demand satisfaction (8.74), showing strong general response synthesis ability. In contrast, platform compliance remains a relatively weaker dimension for most general-purpose models, suggesting that map-specific service constraints are not fully captured by general instruction-following ability.

Additional controlled pairwise diagnostics are provided in Appendix~\ref{app:pairwise_cases}. A retrieval-quality ablation further shows that degrading or removing the retrieved evidence consistently lowers response scores across models, confirming that MapSearchBench captures difficulty beyond pure parametric knowledge (Appendix~\ref{app:retrieval_ablation}).

\begin{table}[t]
\centering
\small
\setlength{\tabcolsep}{5pt}
\begin{tabular}{lccc}
\toprule
\textbf{System} & \textbf{Avg.} & \textbf{HY3 Judge} & \textbf{V4 Judge} \\
\midrule
Hunyuan-3-Preview & \textbf{7.88} & \textbf{8.17} & \textbf{7.60} \\
Ours & \underline{7.18} & 6.97 & 7.39 \\
DeepSeek-V3.1 & 6.83 & 7.21 & 6.45 \\
DeepSeek-V4-Flash & 6.74 & 7.26 & 6.22 \\
\bottomrule
\end{tabular}
\caption{
End-to-end response quality of complete systems. Avg. is the average score over two LLM judges.
}
\vspace{-20pt}
\label{tab:e2e_absolute}
\end{table}

\vspace{-10pt}
\subsection{End-to-End Response Quality}
\vspace{-10pt}
\paragraph{Overall performance.}
We finally evaluate complete systems in an end-to-end setting, where each system receives only the user query and must perform search, interpretation, and response generation jointly. As shown in Table~\ref{tab:e2e_absolute}, Hunyuan-3-Preview achieves the highest average score of 7.88. Our system ranks second with an average score of 7.18, outperforming DeepSeek-V3.1 (6.83) and DeepSeek-V4-Flash (6.74). These results show that a domain-adapted map-search pipeline remains competitive in realistic end-to-end scenarios. Additional discussion is provided in Appendix~\ref{app:e2e_discussion}.
\vspace{-20pt}
\subsection{Cross-Platform Validation}
\label{sec:cross_platform}

To examine whether the taxonomy reflects platform-agnostic query difficulty rather than platform-specific product logic, we sample 500 queries from the publicly available Amap MobilityBench dataset\citep{song2026mobilitybenchbenchmarkevaluatingrouteplanning}, map them onto the MapSearchBench taxonomy using our annotation procedure, and evaluate the same four general-purpose LLMs under the zero-shot setting. As shown in Table~\ref{tab:cross_platform}, all models achieve 74--85\% Macro $G_1$ accuracy on the Amap set, confirming that the taxonomy transfers across platforms and captures intrinsic query complexity rather than platform-specific conventions.

\begin{table}[t]
\centering
\small
\setlength{\tabcolsep}{5pt}
\begin{tabular}{lcc}
\toprule
\textbf{Model} & \textbf{Tencent (N=556)} & \textbf{Amap (N=500)} \\
\midrule
DeepSeek-V3.1 & \textbf{92.3} & 74.6 \\
HY3-Preview & 88.7 & \textbf{85.2} \\
Kimi-K2.6 & 85.8 & 80.0 \\
Qwen3-32B & 84.9 & \textbf{85.2} \\
\bottomrule
\end{tabular}
\caption{
Zero-shot Macro $G_1$ accuracy (\%) on the Tencent and Amap subsets, showing that the intent taxonomy transfers across platforms.
}
\label{tab:cross_platform}
\vspace{-20pt}
\end{table}

\vspace{-15pt}
\section{Related Work}
\vspace{-10pt}
\paragraph{LLM and search-agent benchmarks.}
Recent LLM benchmarks have moved from static knowledge tests toward realistic task execution, including general assistant evaluation~\citep{mialon2023gaia}, tool-user interaction~\citep{yao2024tau}, software engineering~\citep{jimenez2023swe}, web browsing~\citep{wei2025browsecomp}, and deep research workflows~\citep{du2025deepresearch,sharma2025researchrubrics}. These benchmarks motivate our diagnostic evaluation design, but they do not target the map-search pipeline, where routing, spatial intent parsing, evidence grounding, and user-facing response generation must be evaluated separately.
\vspace{-10pt}
\paragraph{Geospatial and map-search evaluation.}
A growing body of work evaluates geographic knowledge, spatial reasoning, and urban understanding in foundation models~\citep{mai2021geoqa,roberts2023gpt4geo,bhandari2023large,gurnee2023language,feng2025citybench,zhou2025urbench,pyo2025frieda}. Closer to map services, MapEval, MapBench, LocalEval, and LocalSearchBench study map-based reasoning, geolocalization, local lifestyle services, and agentic local search~\citep{dihan2024mapeval,ji2026thinking,lan2025benchmarking,he2025localsearchbench}. MapSearchBench differs by using real map-search interactions to jointly evaluate processing-tier routing, macro and micro intent recognition, controlled response generation, and end-to-end system behavior.
\vspace{-10pt}
\paragraph{Adapting LLMs to geospatial and search tasks.}
Prior work enhances LLMs with geospatial knowledge through domain pretraining, knowledge injection, or synthetic spatial data~\citep{manvi2023geollm,deng2024k2,balsebre2024lamp,feng2025citygpt}. Another line of work augments LLMs with retrieval or tool use instead of relying on memorized geographic knowledge~\citep{yu2025spatial,jin2025search,team2025tongyi,hu2025amap}, following broader advances in reasoning-oriented LLMs~\citep{guo2025deepseek}. Our complementary benchmark and framework identifies which stages of intelligent map search benefit from domain adaptation versus general evidence synthesis.

\newpage
\section*{Limitations}

MapSearchBench has several limitations. First, it is constructed from anonymized interactions of a single commercial map application, and may therefore reflect platform-specific user behavior and regional usage patterns. Second, the current benchmark mainly reflects the language and map-search habits observed in the collected data, extending it to multilingual and cross-regional settings is important future work. Third, although we use multiple independent LLM judges and controlled pairwise comparison, LLM-as-a-Judge may still introduce preferences for certain writing styles or response formats. Larger-scale human evaluation would further strengthen the reliability of response-quality assessment. Finally, our end-to-end evaluation contains 73 complex queries, since each sample requires a complete real-system trace covering query understanding, retrieval, and generation with manually verified evidence chains, making large-scale collection impractical. The controlled response set with shared retrieved evidence serves as the primary large-scale generation benchmark, while the end-to-end set is a complementary diagnostic of full-system performance. Expanding this subset and including more system architectures would provide a more comprehensive view of real-world map-search agents.

\bibliography{main}

@article{dihan2024mapeval,
  title={Mapeval: A map-based evaluation of geo-spatial reasoning in foundation models},
  author={Dihan, Mahir Labib and Hassan, Md Tanvir and Parvez, Md Tanvir and Hasan, Md Hasebul and Alam, Md Almash and Cheema, Muhammad Aamir and Ali, Mohammed Eunus and Parvez, Md Rizwan},
  journal={arXiv preprint arXiv:2501.00316},
  year={2024}
}

@article{pyo2025frieda,
  title={FRIEDA: Benchmarking Multi-Step Cartographic Reasoning in Vision-Language Models},
  author={Pyo, Jiyoon and Jiao, Yuankun and Jung, Dongwon and Li, Zekun and Jang, Leeje and Kirsanova, Sofia and Kim, Jina and Lin, Yijun and Liu, Qin and Xie, Junyi and others},
  journal={arXiv preprint arXiv:2512.08016},
  year={2025}
}

@article{ji2026thinking,
  title={Thinking with Map: Reinforced Parallel Map-Augmented Agent for Geolocalization},
  author={Ji, Yuxiang and Wang, Yong and Ma, Ziyu and Hu, Yiming and Huang, Hailang and Hu, Xuecai and Chen, Guanhua and Wu, Liaoni and Chu, Xiangxiang},
  journal={arXiv preprint arXiv:2601.05432},
  year={2026}
}

@inproceedings{mialon2023gaia,
  title={Gaia: a benchmark for general ai assistants},
  author={Mialon, Gr{\'e}goire and Fourrier, Cl{\'e}mentine and Wolf, Thomas and LeCun, Yann and Scialom, Thomas},
  booktitle={The Twelfth International Conference on Learning Representations},
  year={2023}
}

@article{yao2024tau,
  title={$\tau$-bench: A Benchmark for Tool-Agent-User Interaction in Real-World Domains},
  author={Yao, Shunyu and Shinn, Noah and Razavi, Pedram and Narasimhan, Karthik},
  journal={arXiv preprint arXiv:2406.12045},
  year={2024}
}

@article{jimenez2023swe,
  title={Swe-bench: Can language models resolve real-world github issues?},
  author={Jimenez, Carlos E and Yang, John and Wettig, Alexander and Yao, Shunyu and Pei, Kexin and Press, Ofir and Narasimhan, Karthik},
  journal={arXiv preprint arXiv:2310.06770},
  year={2023}
}

@article{wei2025browsecomp,
  title={Browsecomp: A simple yet challenging benchmark for browsing agents},
  author={Wei, Jason and Sun, Zhiqing and Papay, Spencer and McKinney, Scott and Han, Jeffrey and Fulford, Isa and Chung, Hyung Won and Passos, Alex Tachard and Fedus, William and Glaese, Amelia},
  journal={arXiv preprint arXiv:2504.12516},
  year={2025}
}

@article{du2025deepresearch,
  title={DeepResearch Bench: A Comprehensive Benchmark for Deep Research Agents},
  author={Du, Mingxuan and Xu, Benfeng and Zhu, Chiwei and Wang, Xiaorui and Mao, Zhendong},
  journal={arXiv preprint arXiv:2506.11763},
  year={2025}
}

@article{sharma2025researchrubrics,
  title={Researchrubrics: A benchmark of prompts and rubrics for evaluating deep research agents},
  author={Sharma, Manasi and Zhang, Chen Bo Calvin and Bandi, Chaithanya and Wang, Clinton and Aich, Ankit and Nghiem, Huy and Rabbani, Tahseen and Htet, Ye and Jang, Brian and Basu, Sumana and others},
  journal={arXiv preprint arXiv:2511.07685},
  year={2025}
}

@article{mai2021geoqa,
  title={Geographic question answering: challenges, uniqueness, classification, and future directions},
  author={Mai, Gengchen and Janowicz, Krzysztof and Zhu, Rui and Cai, Ling and Lao, Ni},
  journal={AGILE: GIScience series},
  volume={2},
  pages={8},
  year={2021},
  publisher={Copernicus Publications G{\"o}ttingen, Germany}
}

@article{roberts2023gpt4geo,
  title={GPT4GEO: How a Language Model Sees the World's Geography},
  author={Roberts, Jonathan and L{\"u}ddecke, Timo and Das, Sowmen and Han, Kai and Albanie, Samuel},
  journal={arXiv preprint arXiv:2306.00020},
  year={2023}
}

@inproceedings{feng2025citybench,
  title={Citybench: Evaluating the capabilities of large language models for urban tasks},
  author={Feng, Jie and Zhang, Jun and Liu, Tianhui and Zhang, Xin and Ouyang, Tianjian and Yan, Junbo and Du, Yuwei and Guo, Siqi and Li, Yong},
  booktitle={Proceedings of the 31st ACM SIGKDD Conference on Knowledge Discovery and Data Mining V. 2},
  pages={5413--5424},
  year={2025}
}

@inproceedings{zhou2025urbench,
  title={Urbench: A comprehensive benchmark for evaluating large multimodal models in multi-view urban scenarios},
  author={Zhou, Baichuan and Yang, Haote and Chen, Dairong and Ye, Junyan and Bai, Tianyi and Yu, Jinhua and Zhang, Songyang and Lin, Dahua and He, Conghui and Li, Weijia},
  booktitle={Proceedings of the AAAI Conference on Artificial Intelligence},
  volume={39},
  number={10},
  pages={10707--10715},
  year={2025}
}

@article{yu2025spatial,
  title={Spatial-rag: Spatial retrieval augmented generation for real-world spatial reasoning questions},
  author={Yu, Dazhou and Bao, Riyang and Mai, Gengchen and Zhao, Liang},
  journal={arXiv preprint arXiv:2502.18470},
  year={2025}
}

@article{he2025localsearchbench,
  title={LocalSearchBench: Benchmarking Agentic Search in Real-World Local Life Services},
  author={He, Hang and Yue, Chuhuai and Dong, Chengqi and Tian, Mingxue and Chen, Hao and Liu, Zhenfeng and Chai, Jiajun and Wang, Xiaohan and Zhang, Yufei and Liao, Qun and others},
  journal={arXiv preprint arXiv:2512.07436},
  year={2025}
}

@inproceedings{lan2025benchmarking,
  title={Benchmarking and advancing large language models for local life services},
  author={Lan, Xiaochong and Feng, Jie and Lei, Jiahuan and Shi, Xinlei and Li, Yong},
  booktitle={Proceedings of the 31st ACM SIGKDD Conference on Knowledge Discovery and Data Mining V. 2},
  pages={4566--4577},
  year={2025}
}

@article{gurnee2023language,
  title={Language models represent space and time},
  author={Gurnee, Wes and Tegmark, Max},
  journal={arXiv preprint arXiv:2310.02207},
  year={2023}
}

@article{manvi2023geollm,
  title={Geollm: Extracting geospatial knowledge from large language models},
  author={Manvi, Rohin and Khanna, Samar and Mai, Gengchen and Burke, Marshall and Lobell, David and Ermon, Stefano},
  journal={arXiv preprint arXiv:2310.06213},
  year={2023}
}

@inproceedings{bhandari2023large,
  title={Are large language models geospatially knowledgeable?},
  author={Bhandari, Prabin and Anastasopoulos, Antonios and Pfoser, Dieter},
  booktitle={Proceedings of the 31st ACM International Conference on Advances in Geographic Information Systems},
  pages={1--4},
  year={2023}
}

@inproceedings{deng2024k2,
  title={K2: A foundation language model for geoscience knowledge understanding and utilization},
  author={Deng, Cheng and Zhang, Tianhang and He, Zhongmou and Chen, Qiyuan and Shi, Yuanyuan and Xu, Yi and Fu, Luoyi and Zhang, Weinan and Wang, Xinbing and Zhou, Chenghu and others},
  booktitle={Proceedings of the 17th ACM International Conference on Web Search and Data Mining},
  pages={161--170},
  year={2024}
}

@article{balsebre2024lamp,
  title={LAMP: A Language Model on the Map},
  author={Balsebre, Pasquale and Huang, Weiming and Cong, Gao},
  journal={arXiv preprint arXiv:2403.09059},
  year={2024}
}

@inproceedings{feng2025citygpt,
  title={Citygpt: Empowering urban spatial cognition of large language models},
  author={Feng, Jie and Liu, Tianhui and Du, Yuwei and Guo, Siqi and Lin, Yuming and Li, Yong},
  booktitle={Proceedings of the 31st ACM SIGKDD Conference on Knowledge Discovery and Data Mining V. 2},
  pages={591--602},
  year={2025}
}

@article{jin2025search,
  title={Search-r1: Training llms to reason and leverage search engines with reinforcement learning},
  author={Jin, Bowen and Zeng, Hansi and Yue, Zhenrui and Yoon, Jinsung and Arik, Sercan and Wang, Dong and Zamani, Hamed and Han, Jiawei},
  journal={arXiv preprint arXiv:2503.09516},
  year={2025}
}

@article{team2025tongyi,
  title={Tongyi deepresearch technical report},
  author={Team, Tongyi DeepResearch and Li, Baixuan and Zhang, Bo and Zhang, Dingchu and Huang, Fei and Li, Guangyu and Chen, Guoxin and Yin, Huifeng and Wu, Jialong and Zhou, Jingren and others},
  journal={arXiv preprint arXiv:2510.24701},
  year={2025}
}

@article{hu2025amap,
  title={AMAP Agentic Planning Technical Report},
  author={Hu, Yulan and Zhang, Xiangwen and Ouyang, Sheng and Yi, Hao and Xu, Lu and Lang, Qinglin and Tan, Lide and Cheng, Xiang and Ye, Tianchen and Li, Zhicong and others},
  journal={arXiv preprint arXiv:2512.24957},
  year={2025}
}

@article{guo2025deepseek,
  title={DeepSeek-R1 incentivizes reasoning in LLMs through reinforcement learning},
  author={Guo, Daya and Yang, Dejian and Zhang, Haowei and Song, Junxiao and Wang, Peiyi and Zhu, Qihao and Xu, Runxin and Zhang, Ruoyu and Ma, Shirong and Bi, Xiao and others},
  journal={Nature},
  volume={645},
  number={8081},
  pages={633--638},
  year={2025},
  publisher={Nature Publishing Group UK London}
}

@misc{song2026mobilitybenchbenchmarkevaluatingrouteplanning,
      title={MobilityBench: A Benchmark for Evaluating Route-Planning Agents in Real-World Mobility Scenarios}, 
      author={Zhiheng Song and Jingshuai Zhang and Chuan Qin and Chao Wang and Chao Chen and Longfei Xu and Kaikui Liu and Xiangxiang Chu and Hengshu Zhu},
      year={2026},
      eprint={2602.22638},
      archivePrefix={arXiv},
      primaryClass={cs.AI},
      url={https://arxiv.org/abs/2602.22638}, 
}

\section*{Appendix}

\section{Additional Details for MapSearchBench}

This appendix provides additional details for the comparison with existing benchmarks, data examples, model adaptation, prompt templates, shared retrieved evidence, judge reliability, and the release of MapSearchBench.

\subsection{Comparison with Existing Benchmarks}
\label{app:benchmark_comparison}

Table~\ref{tab:benchmark_comparison} compares MapSearchBench with representative map, local-service, and mobility benchmarks. Each prior work has its own strength, such as multimodal QA, broad task coverage, or online A/B validation. The unique contribution of MapSearchBench is being the only benchmark covering the complete map-search decision chain from routing to intent to controlled response to end-to-end evaluation, enabling stage-level diagnosis that is unavailable in existing work.

\begin{table*}[h]
\centering
\small
\setlength{\tabcolsep}{3pt}
\begin{tabular}{p{2.5cm}p{2.4cm}p{2.2cm}p{2.4cm}p{2.3cm}p{2.2cm}p{2.4cm}}
\toprule
& \textbf{MapSearchBench} & \textbf{MapEval\citep{dihan2024mapeval}} & \textbf{LocalSearchBench\citep{he2025localsearchbench}} & \textbf{LocalEval\citep{lan2025benchmarking}} & \textbf{MapBench\citep{ji2026thinking}} & \textbf{MobilityBench\citep{song2026mobilitybenchbenchmarkevaluatingrouteplanning}} \\
\midrule
Core task & Full map-search pipeline & Map / geo-spatial QA & Local life multi-hop QA & Local life services & Image geo-localization & Route-planning agent eval \\
Data source & Real user interactions, Tencent Map & Google Maps API & Meituan platform & Meituan platform & Amap street-view images & Real queries, Amap \\
Scale & 2,513 labeled + 855 controlled + 73 E2E & 700 MC questions & 1.35M merchants + 900 QA & 41 tasks / 15,646 MCQ & 5,000 images & 100K episodes; 7,098 eval subset \\
Task form & Routing + intent + controlled resp. + E2E & Text / API call / visual & Multi-hop QA (3--5 hops) & MCQ (zero-shot) & Coordinate prediction & Agent multi-step tool calls \\
Response quality eval & \checkmark 5-dim LLM-judge + pairwise & $\times$ & \checkmark & $\times$ & $\times$ & $\times$ (pass/fail only) \\
End-to-end eval & \checkmark dedicated subset & $\times$ implicit & $\times$ implicit & $\times$ implicit & \checkmark core setting & \checkmark core metric \\
Pipeline stage diagnosis & \checkmark 4 stages independently & $\times$ & $\times$ & $\times$ & $\times$ & \checkmark intent / planning / tool-use \\
Production deployment & \checkmark production-grade pipeline & $\times$ & $\times$ & \checkmark A/B test & $\times$ & $\times$ \\
Data authenticity & \checkmark real user interaction logs & API-synthesized & Platform data & Platform data & Street-view sampled & \checkmark real anonymized queries \\
\bottomrule
\end{tabular}
\caption{
Comparison between MapSearchBench and existing map, local-service, geospatial, and mobility benchmarks. MapSearchBench is the only benchmark that covers the complete map-search decision chain (routing $\rightarrow$ intent $\rightarrow$ controlled response $\rightarrow$ end-to-end), enabling stage-level diagnosis unavailable in prior work.
}
\label{tab:benchmark_comparison}
\end{table*}

\subsection{Retrieval-Quality Ablation}
\label{app:retrieval_ablation}

The controlled response setting fixes the retrieved evidence for all models, which raises the question of how much retrieval quality matters for response generation. To quantify this, we run a controlled ablation across the four general-purpose LLMs used in the end-to-end evaluation. Under a unified evaluation prompt, each model is provided with (a) the correct retrieved POIs (\textbf{Gold}), (b) a degraded retrieval set in which 50\% of the POIs are randomly replaced by off-topic candidates of the same type (\textbf{Degraded}), and (c) no retrieval at all (\textbf{No-Retrieval}).

Table~\ref{tab:retrieval_ablation} shows that Gold $>$ Degraded $\geq$ No-Retrieval holds across all four models, with a gap of +0.10 to +0.84 points between Gold and No-Retrieval. This confirms that retrieval quality measurably affects response quality, and that MapSearchBench captures difficulty beyond pure parametric knowledge: models cannot obtain high scores by relying on memorized map knowledge alone.

\begin{table}[h]
\centering
\small
\setlength{\tabcolsep}{5pt}
\begin{tabular}{lcccc}
\toprule
\textbf{Model} & \textbf{Gold} & \textbf{Degraded} & \textbf{No-Ret.} & \textbf{$\Delta$} \\
\midrule
DeepSeek-V3.1 & \textbf{8.38} & 8.07 & 7.99 & \textbf{+0.39} \\
Qwen3-32B & \textbf{8.12} & 7.88 & 7.28 & \textbf{+0.84} \\
HY3-Preview & \textbf{8.73} & 8.61 & 8.30 & +0.43 \\
Kimi-K2.6 & \textbf{8.92} & 8.82 & 8.82 & +0.10 \\
\bottomrule
\end{tabular}
\caption{
Retrieval-quality ablation on the controlled response setting. $\Delta$ is the difference between Gold and No-Retrieval. Gold $>$ Degraded $\geq$ No-Retrieval holds across all models, confirming that response quality depends measurably on retrieval quality.
}
\label{tab:retrieval_ablation}
\end{table}

\subsection{Few-Shot Prompting vs. Domain Adaptation}
\label{app:fewshot}

The domain-adapted model in Table~\ref{tab:main-performance} is trained with full in-domain labeled data, raising the question of whether in-context learning alone could substitute for domain adaptation. To isolate this, we evaluate the general-purpose LLMs under both zero-shot and few-shot conditions on the full Macro Intent task ($G_1$ + $G_2$), where the few-shot condition corresponds to the main evaluation in Table~\ref{tab:main-performance}.

Table~\ref{tab:fewshot} shows that few-shot prompting improves $G_1$ by 8--12 points but leaves $G_2$ (fine-grained micro-intent) in the 47--67\% range, well below our SFT model (75.1\% on $G_2$). This confirms that in-context learning cannot substitute for domain adaptation on the harder fine-grained sub-task, and that the gains of our domain-adapted model reflect genuine domain-specific supervision rather than prompt design.

\begin{table}[h]
\centering
\small
\setlength{\tabcolsep}{3.5pt}
\begin{tabular}{lcccccc}
\toprule
& \multicolumn{3}{c}{\textbf{Zero-shot}} & \multicolumn{3}{c}{\textbf{Few-shot}} \\
\cmidrule(lr){2-4}\cmidrule(lr){5-7}
\textbf{Model} & \textbf{All} & \textbf{G1} & \textbf{G2} & \textbf{All} & \textbf{G1} & \textbf{G2} \\
\midrule
DeepSeek-V3.1 & 60.1 & 92.3 & 47.3 & 74.5 & 96.8 & 63.0 \\
HY3-Preview & 46.9 & 88.7 & 39.3 & 77.5 & 95.2 & 66.4 \\
Qwen3-32B & 52.3 & 84.9 & 39.3 & 63.9 & 97.1 & 61.0 \\
Kimi-K2.6 & 57.6 & 85.8 & 53.3 & 66.5 & 97.4 & 53.6 \\
\midrule
Ours (SFT) & \multicolumn{3}{c}{\textbf{84.2}} & \multicolumn{3}{c}{--} \\
\bottomrule
\end{tabular}
\caption{
Zero-shot vs. few-shot Macro Intent accuracy (\%) for general-purpose LLMs. The few-shot setting corresponds to the main evaluation in Table~\ref{tab:main-performance}. Few-shot prompting improves $G_1$ but leaves $G_2$ well below our domain-adapted SFT model, showing that in-context learning cannot substitute for domain adaptation.
}
\label{tab:fewshot}
\end{table}

\subsection{Domain-adapted Model Training}
\label{app:training}

We train the domain-adapted query-understanding component of \textsc{Ours} using full-parameter supervised fine-tuning based on Hunyuan-7B. The training data is derived from real-world online queries, LLM-assisted annotation, and manual correction by domain experts. We remove duplicates between the training data and all evaluation subsets. We train three separate models for the three query-understanding tasks instead of using a single multi-task model, because each task requires a different output schema and decision granularity. Table~\ref{tab:training_data_sizes} summarizes the training data sizes.

\begin{table}[h]
\centering
\small
\setlength{\tabcolsep}{-3pt}
\begin{tabular}{lcc}
\toprule
\textbf{Task} & \textbf{Training Size} & \textbf{Output Format} \\
\midrule
Scene Routing & 2,899 & Single routing label \\
Macro Int. Rec & 3,005 & Intent label or intent-subtype tuple \\
Micro Int. Rec & 3,012 & $G_1, G_2$-Where, $G_3$-What tuple \\
\bottomrule
\end{tabular}
\caption{
Training data sizes for the domain-adapted query-understanding models.
}
\label{tab:training_data_sizes}
\vspace{-20pt}
\end{table}

The fine-tuning hyperparameters are kept similar across the three tasks. Table~\ref{tab:training_hyperparams} reports the configuration used for scene routing; macro and micro intent models use similar settings. Scene routing training converges at around 256 steps and takes approximately 3 hours and 40 minutes. All training runs are conducted on H20 GPUs.

\begin{table}[h]
\centering
\small
\setlength{\tabcolsep}{6pt}
\begin{tabular}{lc}
\toprule
\textbf{Hyperparameter} & \textbf{Value} \\
\midrule
Base model & Hunyuan-7B \\
Fine-tuning method & Full-parameter SFT \\
Sequence length & 2048 \\
Training epochs & 3 \\
Global batch size & 32 \\
Micro batch size & 1 \\
Learning rate & $1 \times 10^{-4}$ \\
Minimum learning rate & $1 \times 10^{-5}$ \\
Evaluation interval & 50 steps \\
Checkpoint interval & 50 steps \\
Number of checkpoints & 2 \\
Warmup token ratio & 0 \\
LR decay token ratio & 1.0 \\
Model-parallel size & 8 \\
Training time & $\sim$3h40m \\
\bottomrule
\end{tabular}
\caption{
Training configuration for the scene-routing model. Macro and micro intent models follow similar settings.
}
\label{tab:training_hyperparams}
\end{table}

At inference time, the query-understanding models are deployed on a single H20 GPU. Since the outputs are constrained to short structured labels, decoding is much faster than open-ended response generation.

\subsection{Simplified Prompt Templates}
\label{app:prompts}

The full prompts used in our experiments are long because they contain taxonomy definitions, formatting constraints, and examples. We will release the full prompts together with the benchmark code after the institutional open-source review process. Here we provide simplified versions to illustrate the input-output format.

\paragraph{Scene Routing.}
The model is asked to assign each query to one processing tier.

\begin{quote}
\small
Given a user query, decide which processing tier should handle it.  
Labels: Traditional Search, AI-Enhanced Search, Agentic Search.
Output only the final label.
\end{quote}

\paragraph{Macro Intent Recognition.}
The model predicts the primary map-search intent and, for deep generic search, a conditional subtype.

\begin{quote}
\small
Given a user query, identify its primary map-search intent.  
Primary intents include Deep Generic Search, Precise Search, POI Question Answering, and Navigation Demand.  
If the primary intent is Deep Generic Search, also output the subtype.  
Output format: \texttt{G1} or \texttt{G1, G2}.
\end{quote}

\paragraph{Micro Intent Recognition.}
The model predicts the primary intent, geographic scope, and semantic target.

\begin{quote}
\small
Given a user query, output three labels:  
$G_1$: primary intent;  
$G_2$-Where: geographic scope;  
$G_3$-What: semantic target.  
Output format: \texttt{G1, G2-Where, G3-What}.
\end{quote}

\paragraph{Controlled Response Generation.}
The model receives a user query and shared retrieved map evidence.

\begin{quote}
\small
Given a user query and retrieved map candidates, generate a concise map-search answer.  
Use only the provided evidence if the query has explicit distance or location constraints.  
Do not fabricate distance, address, business hours, or other POI attributes.  
Organize the answer in a user-friendly format.
\end{quote}

\paragraph{Response Quality Scoring.}
The judge evaluates a model response using the five-dimensional rubric.

\begin{quote}
\small
Given a user query, retrieved evidence, and model response, score the response from 0 to 10 on:  
spatial-temporal integration, user demand satisfaction, platform compliance, retrieval/result processing, and output presentation.  
Provide dimension scores and a brief rationale.
\end{quote}

\paragraph{Controlled Pairwise Comparison.}
The judge compares two anonymized responses under the same query and evidence.

\begin{quote}
\small
Given one user query and two anonymous model responses, decide which response better satisfies the user's map-search need.  
Consider relevance, evidence grounding, spatial constraints, usefulness, and presentation.  
Output: A wins, B wins, or Tie.
\end{quote}

\subsection{Shared Retrieved Evidence}
\label{app:shared_evidence}

For controlled response generation, all models receive the same retrieved map evidence. Each evidence set is produced by the same map-retrieval pipeline and contains a fixed list of candidate POIs and structured metadata. This setting isolates response generation from retrieval variance. Table~\ref{tab:shared_evidence_example} illustrates the evidence format.

\begin{table*}[h]
\centering
\small
\setlength{\tabcolsep}{5pt}
\begin{tabular}{p{4cm}p{12.0cm}}
\toprule
\textbf{Field} & \textbf{Description / Example} \\
\midrule
User query & ``nearby places suitable for couples to watch movies'' \\
Context & Current time, city, and coarse user location. Precise coordinates are removed or masked in the released version. \\
Retrieved candidate fields & POI name, category, address, distance when available, rating, popularity, price, business hours, matched tags, display tags, and short descriptive snippets. \\
Candidate example & A cinema candidate may include category ``cinema'', rating 4.7, distance 1.7 km, business hours 10:00--22:00, and tags such as Dolby cinema, good viewing experience, and convenient location. \\
Expected response behavior & Select relevant cinema candidates, filter irrelevant venues, respect distance constraints, and generate concise recommendations grounded in the provided evidence. \\
\bottomrule
\end{tabular}
\caption{
Example of shared retrieved evidence used in the controlled response setting. Sensitive identifiers, exact coordinates, and user-specific information are removed or masked.
}
\label{tab:shared_evidence_example}
\end{table*}

We retain cases with sparse, noisy, or partially irrelevant retrieved evidence because such imperfections are common in real map search. These cases test whether a model can avoid unsupported claims and organize imperfect evidence responsibly.

\subsection{Representative Task Examples}
\label{app:examples}

Tables~\ref{tab:scene_examples}, \ref{tab:macro_examples}, and~\ref{tab:micro_examples} provide representative examples for the query-understanding tasks. We use translated or anonymized queries where necessary to reduce privacy risk.

\begin{table*}[h]
\centering
\small
\setlength{\tabcolsep}{4pt}
\begin{tabular}{p{8.5cm}p{3.0cm}}
\toprule
\textbf{Query} & \textbf{Scene Label} \\
\midrule
``Starbucks nearby'' & Traditional Search \\
``Where is Baicheng Beach?'' & Traditional Search \\
``nearby 24-hour convenience stores'' & AI-Enhanced Search \\
``highly rated Thai restaurants nearby with private rooms'' & AI-Enhanced Search \\
``plan a weekend trip with museums and parks'' & Agentic Search \\
``find a quiet place nearby with few people and a mountain-top view'' & Agentic Search \\
\bottomrule
\end{tabular}
\caption{
Representative examples for Scene Routing.
}
\label{tab:scene_examples}
\end{table*}

\begin{table*}[h]
\centering
\small
\setlength{\tabcolsep}{4pt}
\begin{tabular}{p{8.5cm}p{4cm}p{2.5cm}}
\toprule
\textbf{Query} & \textbf{G1} & \textbf{G2} \\
\midrule
``How much does bicycle rental cost at Xi'an City Wall?'' & POI Q\&A & -- \\
``How far is it from Tsinghua University to the Palace Museum?'' & Navigation Demand & -- \\
``Where is Baicheng Beach in Xiamen?'' & Precise Search & -- \\
``nearby 24-hour convenience stores'' & Deep Generic Search & Nearby \\
``where can I buy gas-stove batteries nearby'' & Deep Generic Search & Product \\
``popular hotpot restaurants in Chengdu'' & Deep Generic Search & City-level \\
\bottomrule
\end{tabular}
\caption{
Representative examples for Macro Intent Recognition. $G_2$ is defined for Deep Generic Search.
}
\label{tab:macro_examples}
\end{table*}

\begin{table*}[h]
\centering
\small
\setlength{\tabcolsep}{6pt}
\begin{tabular}{p{7cm}ccc}
\toprule
\textbf{Query} & \textbf{G1} & \textbf{G2-Where} & \textbf{G3-What} \\
\midrule
``nearby 24-hour convenience stores'' & Deep Generic & Basic local & Place \\
``restaurants around the railway station'' & Deep Generic & Surrounding-area & Place \\
``charging stations along the highway'' & Deep Generic & Along-route & Place \\
``where can I buy watch straps nearby'' & Deep Generic & Basic local & Product \\
``ancient towns worth visiting in Sichuan'' & Deep Generic & City-level & Knowledge \\
``what are the Three Mountains and Five Sacred Peaks?'' & Deep Generic & National & Knowledge \\
\bottomrule
\end{tabular}
\caption{
Representative examples for Micro Intent Recognition. $G_2$-Where captures spatial scope, while $G_3$-What captures semantic target.
}
\label{tab:micro_examples}
\end{table*}

\subsection{Judge Agreement}
\label{app:judge_agreement}

We analyze agreement among the three LLM judges used for controlled response scoring. Table~\ref{tab:judge_agreement} reports both response-level and model-level correlations. Response-level correlations measure agreement on individual model responses, while model-level correlations measure agreement over the average scores of the evaluated models.

\begin{table*}[h]
\centering
\small
\setlength{\tabcolsep}{5pt}
\begin{tabular}{lcccccc}
\toprule
\multirow{2}{*}{\textbf{Judge Pair}} 
& \multicolumn{3}{c}{\textbf{Response-level}} 
& \multicolumn{3}{c}{\textbf{Model-level}} \\
\cmidrule(lr){2-4}\cmidrule(lr){5-7}
& \textbf{Pearson} & \textbf{Spearman} & \textbf{Kendall}
& \textbf{Pearson} & \textbf{Spearman} & \textbf{Kendall} \\
\midrule
HY3 vs. V4 & 0.753 & 0.729 & 0.554 & 0.982 & 0.970 & 0.908 \\
HY3 vs. DS-V3.1 & 0.714 & 0.681 & 0.515 & 0.908 & 0.906 & 0.775 \\
V4 vs. DS-V3.1 & 0.681 & 0.644 & 0.481 & 0.933 & 0.897 & 0.800 \\
\bottomrule
\end{tabular}
\caption{
Agreement among LLM judges for controlled response evaluation.
}
\label{tab:judge_agreement}
\end{table*}
\begin{table*}[!htbp]
\centering
\small
\setlength{\tabcolsep}{4pt}
\begin{tabular}{p{2.3cm}p{12.1cm}}
\toprule
\textbf{Item} & \textbf{Content} \\
\midrule
Pair 
& Qwen3-32B vs. GPT-OSS-120B \\
\midrule
User query 
& ``Where can I buy music discs?'' \\
\midrule
Retrieved evidence 
& The retrieved map results do not contain a direct CD, DVD, or audio-disc store. The available results mainly include a music tutoring center, a piano and instrument store, a music bar, a music training center, and a music-themed restaurant. \\
\midrule
Qwen3-32B response 
& The model first states that the current map results do not include a store that directly sells music discs. It then recommends related alternatives from the retrieved evidence, such as instrument stores and music-themed venues, while making clear that these places are alternatives rather than direct matches. \\
\midrule
GPT-OSS-120B response 
& The model presents several plausible-looking audio or CD stores, such as Huaxing Audio-Video Mall, Chikan Xinhua Bookstore, Starlight Audio-Video Store, and Ledong Audio Specialty Store. These venues are not included in the retrieved evidence. \\
\midrule
Pairwise judgment 
& Both judges select Qwen3-32B as the better answer. The main reason is that Qwen3-32B remains grounded in the provided evidence, whereas GPT-OSS-120B introduces unsupported venues. \\
\bottomrule
\end{tabular}
\caption{
A representative controlled pairwise case where Qwen3-32B is preferred over GPT-OSS-120B because it better respects the retrieved evidence.
}
\label{tab:pairwise_case_qwen_gptoss}
\end{table*}
The response-level correlations show moderate to strong agreement, while the model-level correlations are high. This indicates that individual response scores may vary across judges, but the overall model rankings are stable under the multi-judge protocol.

\subsection{Judge Overlap}
\label{app:judge_overlap}

Two judge families also appear among the evaluated systems. We therefore report individual judge scores, cross-judge averages, and the agreement statistics in Table~\ref{tab:judge_agreement}. The high model-level rank correlations suggest that the main rankings are not driven by a single evaluator. Nevertheless, a fully disjoint judge panel and larger-scale human calibration remain important future directions.

\subsection{Data Release}
\label{app:release}
MapSearchBench is built from anonymized real-world user interactions collected from a commercial map application. The benchmark has passed the institutional sensitive-data review process. We have released 10\% of the benchmark samples and the complete desensitized inference prompts in an anonymous repository\footnote{\url{https://anonymous.4open.science/r/MapSearchBench-0336}}. Upon paper acceptance, we plan to release the full public version of the benchmark, including representative anonymized examples for each task, task labels, prompt templates, scoring rubrics, and evaluation scripts. Sensitive location expressions, exact coordinates, user identifiers, phone numbers, and other personally identifiable information are removed or masked before release.

For data fields that cannot be released due to privacy or platform constraints, we will provide a redacted version and an evaluation harness that allows external models to be evaluated under the same protocol. The appendix examples illustrate the released data format and annotation schema.

\subsection{End-to-End Discussion}
\label{app:e2e_discussion}

\paragraph{Controlled versus end-to-end evaluation.}
The end-to-end results complement the controlled response evaluation. In the controlled setting, all models receive the same retrieved evidence, so the evaluation mainly reflects response organization ability. In contrast, the end-to-end setting additionally tests whether a system can obtain useful evidence, interpret the query under map-specific constraints, and decide how to answer when evidence is incomplete or uncertain. The ranking difference between the two settings suggests that controlled response quality alone is insufficient for assessing practical map-search systems. A model that writes strong answers given evidence may still face difficulties when it must acquire and ground that evidence by itself.

\paragraph{Implications.}
The competitive end-to-end score of our system suggests that domain-adapted map-search pipelines can provide reliable user-facing responses when grounded map evidence is available. At the same time, the remaining gap to Hunyuan-3-Preview indicates that end-to-end map-search agents still benefit from broader evidence coverage and more proactive answer synthesis. This observation points to a practical direction for future systems: combining the factual grounding and service-boundary control of production map search with the richer evidence aggregation and response organization abilities of online LLMs.

\subsection{Full Efficiency Results}
\label{app:efficiency_full}

\begin{figure}[htbp]
\centering
\includegraphics[width=\linewidth]{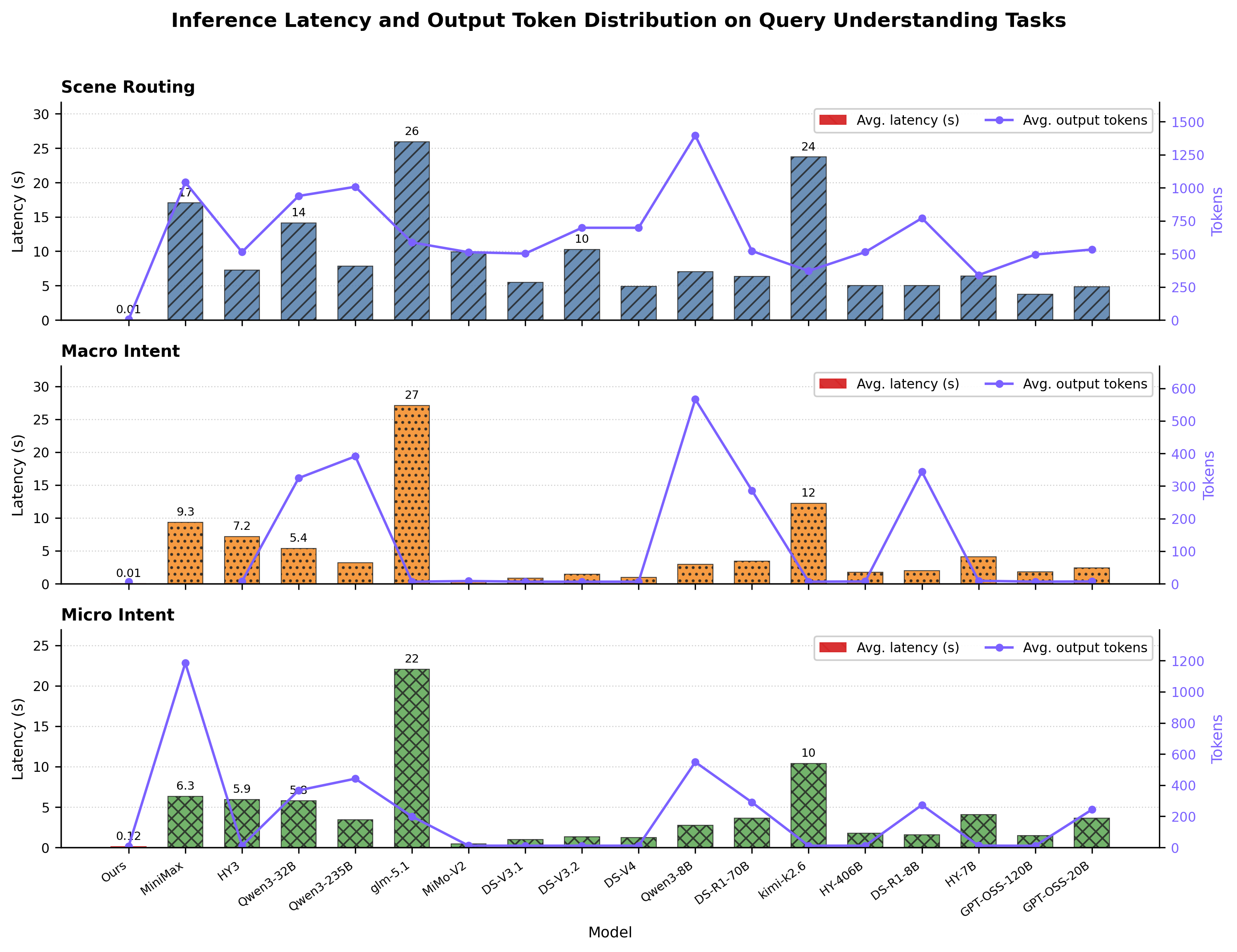}
\caption{
Inference latency and output-token distribution on query understanding tasks for all evaluated models.
}
\label{fig:latency_token_full}
\end{figure}

\subsection{Controlled Pairwise Diagnostics}
\label{app:pairwise_cases}

\begin{figure}[htbp]
\centering
\includegraphics[width=\linewidth]{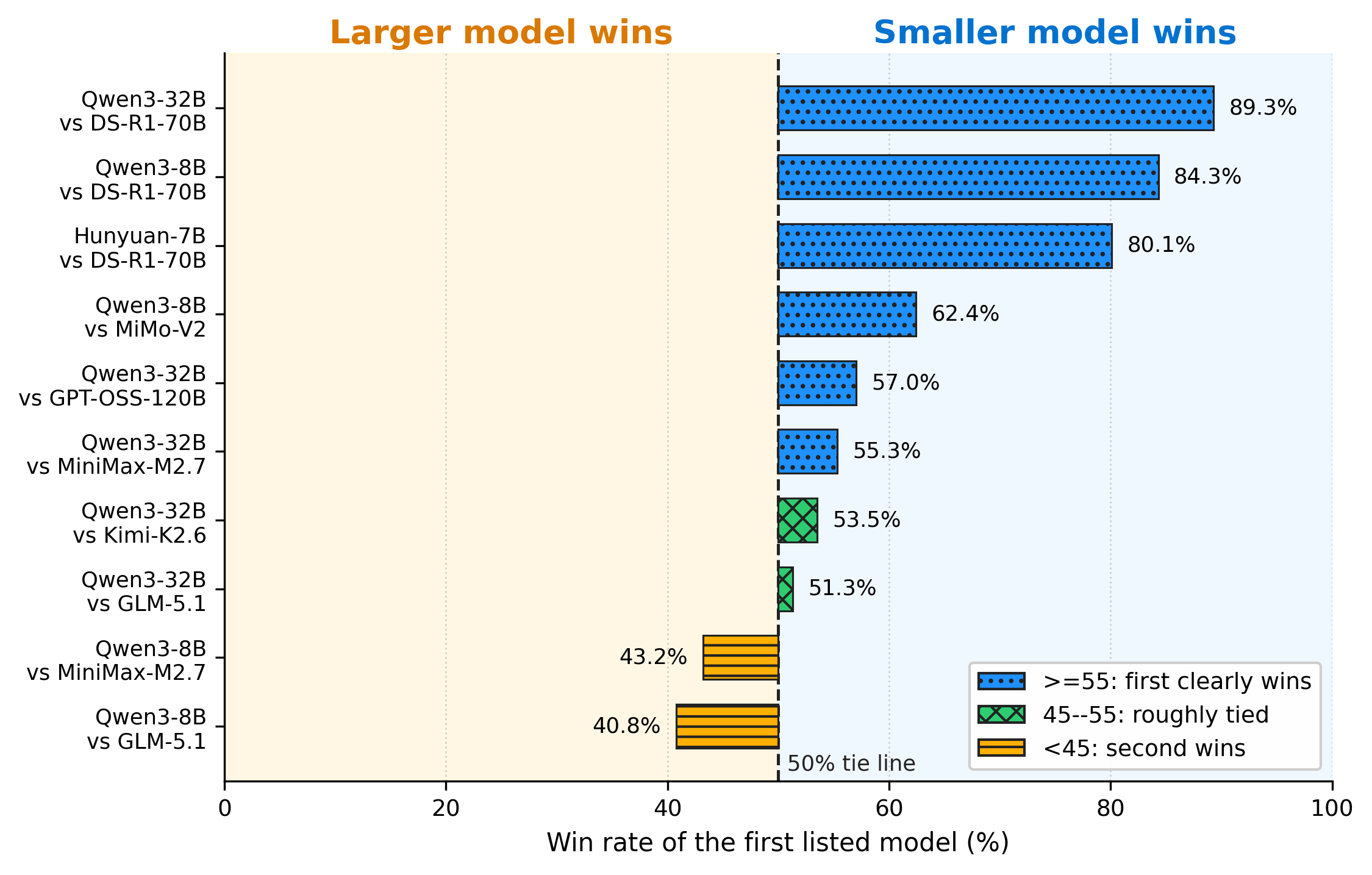}
\caption{
Pairwise win rates for selected small-over-large model comparisons under shared retrieved evidence.
}
\label{fig:controlled_pairwise_app}
\vspace{-20pt}
\end{figure}

This appendix reports the controlled pairwise results in Figure~\ref{fig:controlled_pairwise_app} and a representative grounding case in Table~\ref{tab:pairwise_case_qwen_gptoss}.

\paragraph{Pairwise validation.}
The absolute response scores suggest that some smaller or medium-sized models can outperform substantially larger models in the controlled setting. To examine whether this pattern is merely an artifact of independent score calibration, we conduct controlled pairwise comparisons on selected small-over-large model pairs. For each comparison, two model responses to the same query and the same retrieved evidence are anonymized, randomly ordered, and judged side by side. As shown in Figure~\ref{fig:controlled_pairwise_app}, the small-over-large pattern remains in several pairs: Qwen3-8B wins against DeepSeek-R1-Distill-Llama-70B in 84.3\% of comparisons, and Hunyuan-7B wins in 80.1\% against the same baseline. Qwen3-32B also remains competitive against larger or stronger systems, achieving 57.0\% against GPT-OSS-120B and 53.5\% against Kimi-K2.6. These results suggest that the pattern is not solely caused by independent scoring, but also appears when judges directly compare two answers under identical evidence.

\paragraph{Qualitative analysis.}
We manually inspect pairwise cases where a smaller model is preferred over a larger model. The main reason is not that smaller models generate more detailed responses, but that they more consistently respect the retrieved evidence and query constraints. In several cases, larger models produce fluent answers but introduce unsupported venues, ignore distance or category constraints, or fail to flag that the retrieved results do not directly match the user intent. Smaller models can therefore win when they are more conservative and better grounded in the provided evidence.

Table~\ref{tab:pairwise_case_qwen_gptoss} shows a representative case where Qwen3-32B is preferred over GPT-OSS-120B. The user asks for places to buy music discs. The retrieved map evidence contains music-related venues, but does not contain a direct CD/DVD or audio-disc store. Qwen3-32B explicitly states this evidence gap and recommends related alternatives based on the retrieved results. In contrast, GPT-OSS-120B generates several plausible-looking audio stores that are not present in the retrieved evidence. Both judges prefer Qwen3-32B because it is more faithful to the evidence and avoids unsupported venue hallucination.

\end{document}